\documentclass[a4paper,11pt]{article}
\usepackage{jheppub}
\makeatletter
\providecommand{\@fpheader}{}
\makeatother
\usepackage{xcolor}
\usepackage{orcidlink}

\title{Lyapunov exponent and chaos bound for a regular AdS black hole in quasi-topological gravity}

\author[a,b,c]{Jing Zeng,}
\emailAdd{zengj2025@lzu.edu.cn}

\author[a,b,c]{Hao Xie\orcidlink{0009-0001-8207-2520},}
\emailAdd{xieh2017@lzu.edu.cn}

\author[d]{Si-Jiang Yang\orcidlink{0000-0002-8179-9365}\footnote{Corresponding author},}
\emailAdd{yangsj@hainanu.edu.cn}

\author[a,b,c]{and Yu-Xiao Liu\orcidlink{0000-0002-4117-4176}\footnote{Corresponding author}}
\emailAdd{liuyx@lzu.edu.cn}

\affiliation[a]{Key Laboratory of Quantum Theory and Applications of MoE, Lanzhou Center for Theoretical Physics, Lanzhou University, Lanzhou 730000, China\vspace{0.1cm}}

\affiliation[b]{ Key Laboratory of Theoretical Physics of Gansu Province, Institute of Theoretical Physics $\&$ Research Center of Gravitation, Lanzhou University, Lanzhou 730000, China \vspace{0.1cm}}

\affiliation[c]{School of Physical Science and Technology, Lanzhou University, Lanzhou 730000, China \vspace{0.1cm}}

\affiliation[d]{Center for Theoretical Physics, School of Physics and Optoelectronic Engineering, Hainan University, Haikou 570228, China \vspace{0.1cm}}

\abstract{We investigate the Lyapunov exponent as a dynamical probe of thermodynamic phase transitions in a five-dimensional charged regular Anti-de Sitter black hole in quasi-topological gravity. The black hole exhibits a characteristic van der Waals-like phase structure, featuring a first-order small-to-large black hole phase transition below the critical temperature and a second-order phase transition at the critical point. The Lyapunov exponent exhibits a discontinuous jump across the first-order phase transition, with the difference between its values for the coexisting small and large black hole phases serving as a natural order parameter. This order parameter vanishes continuously upon approaching the critical point, exhibiting an exponent of $\beta = 1/2$, in agreement with mean-field universality.  
Furthermore, we find that the Lyapunov exponent violates the chaos bound within certain parameter ranges. Notably, extending previous findings, we demonstrate that such violations can occur not only in thermodynamically stable black hole phases but also in the unstable intermediate phase. Our findings establish the Lyapunov exponent as a powerful dynamical probe of black hole phase transitions and critical phenomena, highlighting an intimate connection between orbital instability and thermodynamic criticality.
}

\begin{document}
\maketitle
\flushbottom

\section{Introduction}

Since its inception in the early 1970s, black hole thermodynamics has evolved into a cornerstone of theoretical physics, bridging gravitation, quantum field theory, and statistical mechanics~\cite{Witten:2024upt,Padmanabhan_2010}. The seminal discovery that black holes obey four laws analogous to those of classical thermodynamics~\cite{Bardeen1973,Bekenstein1972,PhysRevLett.26.1344,PhysRevD.9.3292}, coupled with the identification of black hole entropy as proportional to the horizon area~\cite{PhysRevD.7.2333}, has profoundly deepened our understanding of the intricate interplay among gravity, thermodynamics, and quantum theory.

Anti-de Sitter (AdS) black hole thermodynamics is of particular interest owing to its rich phase structure and relevance to the anti-de Sitter/conformal field theory (AdS/CFT) correspondence~\cite{Maldacena:1997re,Witten:1998qj}. Notably, the Hawking–Page transition between thermal AdS space and a large Schwarzschild AdS black hole~\cite{Hawking:1982dh} admits a holographic interpretation as a confinement/deconfinement transition in the dual large-$N$ gauge theory~\cite{Witten:1998zw}. Charged AdS black holes, in contrast, exhibit a phase structure reminiscent of that of a van der Waals fluid~\cite{Chamblin:1999tk,Chamblin:1999hg}. This analogy becomes particularly manifest in the extended thermodynamic phase space, where the negative cosmological constant is identified with pressure, its conjugate quantity with volume, and the black hole mass with enthalpy~\cite{Kastor_2009,Xiao:2023lap,Xiao:2025gle}. Within this framework, charged AdS black holes exhibit van der Waals-like phase transitions and share the same critical exponents as the van der Waals fluid, placing them in the same mean-field universality class~\cite{Kubiz_k_2012}. Beyond this analogy, subsequent studies have revealed a rich variety of thermodynamic phenomena~\cite{Cai_2013,Cheng_2016,Cheng:2024hxh,Cheng:2024efw,Yang:2021ljn}, including triple points~\cite{Altamirano_2013,Altamirano_2014,Wei_2014}, reentrant phase transitions~\cite{Frassino_2014}, and isolated critical points~\cite{Dolan_2014,hu2025quantumanomalytriggersviolation,Belhaj_Ahmed_2023,Yang_2025}.

The rich thermodynamic behavior of conventional AdS black holes naturally raises the question of whether similar phase structures and universal properties persist in regular black hole spacetimes~\cite{Ma:2025dee}. The study of regular black holes is primarily motivated by the occurrence of spacetime singularities in general relativity, whose resolution remains a fundamental challenge in gravitational physics. One promising approach to addressing this problem is to construct black hole geometries in which curvature invariants remain finite throughout spacetime~\cite{Liu:2026dsu}. Prominent examples include the Bardeen and Hayward black holes~\cite{bardeen1968non,Hayward_2006}, which can be realized within Einstein gravity coupled to nonlinear electrodynamics. A conceptually distinct approach is provided by quasi-topological gravity, in which an infinite tower of higher-curvature corrections can give rise to regular black hole solutions in spacetime dimensions $D\geq5$ without invoking exotic matter sources~\cite{Bueno:2024eig,bueno2024regularblackholespure,Oliva_2010,Myers_2010,Dehghani_2012}. The emergence of regular black holes through a purely gravitational mechanism offers a compelling arena for investigating not only the universality of black hole thermodynamics but also its underlying connections with orbital dynamics and instability.

The Lyapunov exponent provides a natural measure of dynamical stability and chaos by quantifying the exponential rate at which nearby trajectories in phase space diverge or converge~\cite{LYAPUNOV01031992,Hashimoto_2017,Dalui_2019}. Remarkably, in the framework of the AdS/CFT correspondence, the Lyapunov exponent characterizing quantum chaos has been conjectured to obey a universal upper bound~\cite{Maldacena:2015waa}. Whether a similar bound applies to the Lyapunov exponent characterizing classical orbital instability in black hole spacetimes remains an intriguing question~\cite{Hashimoto_2017}. In black hole spacetimes, it has been widely used to characterize unstable circular geodesics~\cite{Cardoso_2009,Fernando_2012,Sota_1996,Kan_2022}, and recent studies have suggested that it can also serve as a dynamical probe of thermodynamic phase transitions~\cite{Guo_2022}, much like quasinormal modes~\cite{Jing:2008an,Berti:2008xu,Liu:2014gvf,Mahapatra:2016dae,Zou:2017juz} and photon spheres~\cite{Wei:2017mwc,Wei:2018aqm,Xu:2019yub,Du:2022quq}. In the constrained phase space, the Lyapunov exponent of unstable test-particle orbits has been connected to the phase transition of Reissner--Nordstr\"om AdS black holes~\cite{Guo_2022}.


A central motivation of this work is to understand the extent to which the connection between orbital instability and thermodynamic criticality persists beyond Einstein gravity, particularly in the presence of higher-curvature corrections that regularize the black hole geometry. Of particular interest is whether the Lyapunov exponent can serve as a dynamical diagnostic of black hole phase transitions and encode their universal critical behavior. A further question concerns whether the orbital Lyapunov exponent respects the conventional chaos bound and how its behavior is related to the underlying thermodynamic phase structure. To this end, we investigate the Lyapunov exponent of unstable circular null geodesics in charged regular AdS black holes in quasi-topological gravity, in which the higher-curvature couplings form a particular infinite series.

Our analysis reveals a characteristic van der Waals-like phase structure for the five-dimensional charged regular AdS black hole, as evidenced by the swallowtail behavior of the Gibbs free energy. The Lyapunov exponent exhibits a corresponding nonmonotonic behavior and undergoes an abrupt discontinuity across the first-order phase transition between small and large black holes. Remarkably, the difference between the Lyapunov exponents of the coexisting phases serves as a natural order parameter, vanishing continuously at the critical point with a critical exponent of $\beta \simeq 1/2$. This mean-field scaling suggests that the critical behavior encoded in the Lyapunov exponent is robust against the higher-curvature corrections considered here. Furthermore, the orbital Lyapunov exponent is found to exceed the conventional chaos bound within the parameter range explored. These findings shed new light on the relationship between orbital instability and thermodynamic criticality beyond Einstein gravity.

This paper is organized as follows. In Sec.~\ref{sec:regular}, we introduce the charged regular AdS black hole solutions in quasi-topological gravity and examine their thermodynamic phase structure. In Sec.~\ref{sec:lyapunov}, we derive the Lyapunov exponent associated with unstable circular null geodesics, investigate its behavior across thermodynamic phase transitions, and examine the validity of the chaos bound. Finally, Sec.~\ref{sec:conclusion} summarizes our main findings and discusses their physical implications.

\section{Charged regular black holes in quasi-topological gravity and their thermodynamics}
\label{sec:regular}

In recent years, regular black hole solutions in quasi-topological gravity have attracted considerable interest. The Bardeen and Hayward solutions rely on nonlinear electrodynamics for their regularity. In quasi-topological gravity, by contrast, curvature singularities are resolved by purely gravitational theory. In this section, we review charged regular AdS black hole solutions in quasi-topological gravity and investigate their thermodynamic phase structure.

\subsection{Charged regular AdS black holes in quasi-topological gravity}

We begin by considering the action for quasi-topological gravity coupled to a Maxwell field~\cite{PhysRevD.111.104009,Aguayo_2025,Hennigar_2025}:
\begin{equation}
    \mathcal{I} = \mathcal{I}_{\text{QT}} + \mathcal{I}_{\text{EM}},
    \label{eq:action}
\end{equation}
where
\begin{align}
    \mathcal{I}_{\text{QT}} &= \frac{1}{16\pi G_{\text{N}}}\int d^D x \sqrt{-g} \left(R - 2\Lambda + \sum_{n=2}^{\infty} \tilde{\alpha}_n \mathcal{Z}_n\right),
    \\[4pt]
    \mathcal{I}_{\text{EM}} &= -\frac{1}{16\pi G_{\text{N}}}\int d^D x \sqrt{-g} F_{\mu\nu}F^{\mu\nu}.
    \label{eq:EM_action}
\end{align}
Here, \(R\) is the Ricci scalar, \(F_{\mu\nu}\) is the Maxwell field strength tensor, \(\Lambda\) denotes the cosmological constant, and \(\mathcal{Z}_n\) represents the \(n\)th-order quasi-topological curvature invariant. The invariants \(\mathcal{Z}_n\) satisfy the following recursion relation~\cite{Bueno_2020}:
\begin{align}
    \mathcal{Z}_{n+5} = &-\frac{3(n+3)}{2(n+1)D(D-1)} \mathcal{Z}_1 \mathcal{Z}_{n+4} + \frac{3(n+4)}{2n D(D-1)} \mathcal{Z}_2 \mathcal{Z}_{n+3} \nonumber \\
    &-\frac{(n+3)(n+4)}{2n(n+1)D(D-1)} \mathcal{Z}_3 \mathcal{Z}_{n+2}.
    \label{eq:Zn_recursive}
\end{align}
Thus, once the first five curvature densities \(\{\mathcal{Z}_1,\ldots,\mathcal{Z}_5\}\) are specified, all higher-order densities can be systematically constructed through this recursion relation.

To construct static, spherically symmetric black hole solutions, we adopt the following metric ansatz:
\begin{equation}
    \mathrm{d}s^2 = -N(r)^2 f(r) \mathrm{d}t^2 + \frac{\mathrm{d}r^2}{f(r)} + r^2 \Omega_{ij} \mathrm{d}x^i \mathrm{d}x^j,
    \label{eq:metric}
\end{equation}
where \(\Omega_{ij}\) denotes the metric on the \((D-2)\)-dimensional unit sphere \(S^{D-2}\). Using the reduced Lagrangian method~\cite{MarkEFels_2002,SDeser_2003}, the gravitational action becomes
\begin{align}
    \mathcal{I}_{\text{QT}} &= \frac{(D-2)\Omega_{D-2}}{16\pi G_{\text{N}}} \int \mathrm{d}t\,\mathrm{d}r\, N(r) \frac{\mathrm{d}}{\mathrm{d}r}\bigl[ r^{D-1} h(\psi) \bigr],
    \label{eq:red_Lag}
\end{align}
where \(\Omega_{D-2}\) is the volume of the unit \((D-2)\)-sphere, and the function \(h(\psi)\) encodes the contributions from the cosmological constant, the Einstein–Hilbert term, and the higher-order quasi-topological curvature invariants, taking the form
\begin{align}
    h(\psi) &= -\frac{2\Lambda}{(D-1)(D-2)} + \psi + \sum_{n=2}^{\infty} \frac{D-2n}{D-2}\, \tilde{\alpha}_n \psi^n,
    \label{eq:h_psi}\\
    \psi &\equiv \frac{1-f(r)}{r^2}.
    \label{eq:psi}
\end{align}
The reduction of the Maxwell term can be performed in an analogous manner. With the static one-form potential $A = \Phi(r) \mathrm{d}t$, the Maxwell term in the action reduces to
\begin{align}
    \mathcal{I}_{\text{EM}} &= \frac{\Omega_{D-2}}{8\pi G_{\text{N}}} \int \mathrm{d}r \frac{r^{D-2} [\Phi'(r)]^2}{N(r)}.
    \label{eq:EM_red}
\end{align}
Varying the total reduced action with respect to $N$, $f$, and $\Phi$ yields the field equations:
\begin{align}
    h'(\psi) N'(r) &= 0, \label{eq:var_N} \\
    \bigl[r^{D-1} h(\psi)\bigr]' &= -\frac{16\pi G_{\text{N}}}{(D-2)\Omega_{D-2}} \frac{\delta \mathcal{I}_{\text{EM}}}{\delta N}, \label{eq:var_f} \\
    \Phi(r) &= \sqrt{\frac{D-2}{2(D-3)}} \frac{q}{r^{D-3}}, \label{eq:Phi}
\end{align}
where $q$ is proportional to the electric charge. From Eq.~\eqref{eq:var_N}, we conclude $N$ is a constant and set $N=1$. 
Integrating Eq.~\eqref{eq:var_f} yields
\begin{equation}
    h(\psi) = \frac{m}{r^{D-1}} - \frac{q^2}{r^{2D-4}},
    \label{eq:h_sol}
\end{equation}
where the integration constant $m$ relates to the ADM mass through
\begin{align}
    M &= \frac{m (D-2) \Omega_{D-2}}{16\pi G_{\text{N}}}.
    \label{eq:M_def}
\end{align}

The choice of the coupling constants \(\tilde{\alpha}_n\) plays a crucial role in determining the geometric properties of the resulting black hole spacetime. In particular, an appropriate selection of these parameters allows for the construction of regular black hole solutions in which spacetime singularities are absent~\cite{Hennigar_2025}. Among the various models introduced in Ref.~\cite{Hennigar_2025}, Model IV is of particular interest to the present study owing to its rich thermodynamic phase structure, which provides an appealing framework for exploring the relationship between black hole thermodynamics and particle dynamics. We therefore focus on Model IV, characterized by the following choice of coupling constants:
\begin{equation}
        \tilde{\alpha}_n = \frac{1-(-1)^n}{2}\,\alpha^{\,n-1}.
    \label{eq:alpha_n}
\end{equation}
With this prescription, only the odd-order curvature corrections contribute, while all even-order contributions vanish.

By substituting Eq.~(\ref{eq:alpha_n}) into the field equations, the metric function is given by~\cite{Hennigar_2025}
\begin{equation}
    f(r) = 1 + \frac{r^2\bigl[1-\sqrt{1+4\alpha^2\mathcal{S}(r)^2}\,\bigr]}{2\alpha^2\mathcal{S}(r)},
    \label{eq:f_r}
\end{equation}
where
\begin{equation}
    \mathcal{S}(r) = \frac{2\Lambda}{(D-1)(D-2)} + \frac{m}{r^{D-1}} - \frac{q^2}{r^{2D-4}}.
    \label{eq:S_def}
\end{equation}

The event horizon $r_{\text{h}}$ is determined by $f(r_{\text{h}})=0$. To verify the regularity of this spacetime, we examine the near-origin behavior of the metric function \(f(r)\), which admits the following expansion:
\begin{equation}
    f(r) = 1 - \frac{r^2}{|\alpha|} + \mathcal{O}(r^3).
    \label{eq:f_near0}
\end{equation}
Based on Eq.~\eqref{eq:f_near0}, near $r=0$, the charged AdS black hole solution given by Eq.~\eqref{eq:metric} smoothly reduces to a regular spacetime with a finite limiting value of $f(r)$. Consequently, all timelike and null geodesics are complete and can be extended through $r=0$. Moreover, the Ricci and Kretschmann scalars remain finite at $r=0$~\cite{Hennigar_2025}. These results establish that the spacetime is nonsingular.

\subsection{Thermodynamics and phase transitions}\label{Sec:phase transition}

In extended phase space thermodynamics, the negative cosmological constant and the black hole mass are interpreted as thermodynamic pressure and enthalpy, respectively~\cite{Kastor_2009}. The first law and the Smarr relation for the charged regular AdS black hole then read~\cite{Hennigar_2025}:
\begin{align}
    \mathrm{d}M &= T\,\mathrm{d}S + \Phi_{\text{EM}}\,\mathrm{d}Q + V\,\mathrm{d}P + \Psi\,\mathrm{d}\alpha,
    \label{eq:1st_law}
\\[4pt]
    (D-3)M &= (D-2)TS + (D-3)\Phi_{\text{EM}} Q - 2VP + 2\Psi\alpha,
    \label{eq:Smarr}
\end{align}
where \(T\) and \(S\) denote the Hawking temperature and Wald entropy, respectively, while \(Q\) and \(\Phi_{\mathrm{EM}}\) are the electric charge and its conjugate electric potential. The thermodynamic volume \(V\) and the quantity \(\Psi\) are the thermodynamic conjugates of the pressure \(P\) and the coupling constant \(\alpha\), respectively.

The explicit thermodynamic quantities are~\cite{Hennigar_2025}
\begin{align}
    M = &\frac{(D-2)\Omega_{D-2} q^2 r_{\text{h}}^{3-D}}{16\pi G_{\text{N}}}
        + \frac{(D-2)\Omega_{D-2} r_{\text{h}}^{D-3}}{16\pi G_{\text{N}}\bigl(1-\frac{\alpha^2}{r_{\text{h}}^4}\bigr)}
        + \frac{(D-2)\Omega_{D-2} r_{\text{h}}^{D-1}}{16\pi G_{\text{N}} l^2},
    \label{eq:M_IV}
\\[4pt]
    T = &\frac{r_{\text{h}}^{-3-2D}}{4l^2\pi(\alpha^2+r_{\text{h}}^4)}\biggl\{
        -(D-3)l^2 q^2 r_{\text{h}}^4(\alpha^2-r_{\text{h}}^4)^2+ r_{\text{h}}^{2D}\Big[(D-1)\alpha^4 \nonumber
        \\
        & - (D+1)l^2\alpha^2 r_{\text{h}}^2
        - 2(D-1)\alpha^2 r_{\text{h}}^4
        + (D-3)l^2 r_{\text{h}}^6
        + (D-1)r_{\text{h}}^8\Big]\biggr\},
    \label{eq:T_IV}
\\[4pt]
    S = &-\frac{(D-2)\Omega_{D-2} r_{\text{h}}^{D+2}}{4(D+2)\alpha^2 G_{\text{N}}}\biggl[
        {}_2F_1\!\left(1,\frac{D+2}{4};\frac{D+6}{4};\frac{r_{\text{h}}^4}{\alpha^2}\right) \nonumber
        \\
        &- 2\;{}_2F_1\!\left(2,\frac{D+2}{4};\frac{D+6}{4};\frac{r_{\text{h}}^4}{\alpha^2}\right)
        \biggr],
    \label{eq:S_IV}
\\[4pt]
    Q = &\frac{\sqrt{2(D-2)(D-3)}}{8\pi G_{\text{N}}}\Omega_{D-2}\,q,\quad \Phi_{\text{EM}} =\sqrt{\frac{D-2}{2(D-3)}}\,\frac{q}{r_{\text{h}}^{D-3}},    
\\[4pt]
    P = &\frac{(D-1)(D-2)}{16\pi G_{\text{N}} l^2},\quad V = \frac{\Omega_{D-2} r_{\text{h}}^{D-1}}{D-1},
\end{align}
where $l$ denotes the AdS radius, related to the cosmological constant by 
\begin{equation}
    \Lambda =-\frac{(D-1)(D-2)}{2l^2}.
\end{equation}
Introducing the specific volume $v$ and the molecular parameter $b$~\cite{Hennigar_2025},
\begin{align}
    v = \frac{4G_{\text{N}}}{D-2}\, r_{\text{h}},\qquad
    b = \frac{4G_{\text{N}}}{D-2}\sqrt{\alpha},
    \label{eq:v_b}
\end{align}
and setting $G_{\text{N}}=1$, the equation of state can be readily derived from Eq.~\eqref{eq:T_IV} and, in five dimensions, takes the following explicit form:
\begin{align}
    P = \frac{T v^3 (b^4 + v^4)}{(b^4 - v^4)^2}
        + \frac{2}{243\pi v^6}\left[256 q^2 - \frac{81 v^8 (v^4 - 3b^4)}{(b^4 - v^4)^2}\right].
    \label{eq:EOS_5D}
\end{align}
The Gibbs free energy $G = M - TS$ for the five-dimensional case is
\begin{align}
        G =&\frac{\pi}{16 }\Bigg\{
        -15\pi T \alpha^{3/2}
        \left(2\arctan\frac{r_{\text{h}}}{\sqrt{\alpha}}
        + \ln\left|1 - \frac{2\sqrt{\alpha}}{\sqrt{\alpha}+r_{\text{h}}}\right|\right)+ \frac{1}{r_{\text{h}}^2(r_{\text{h}}^4-\alpha^2)^2}
        \Big[9q^2\alpha^4 \nonumber
        \\
        &  + r_{\text{h}}^4\big(-18q^2\alpha^2
        - 20\pi T\alpha^4 r_{\text{h}}
        + 9q^2 r_{\text{h}}^4 + 3\alpha^2 r_{\text{h}}^4
        + 34\pi T\alpha^2 r_{\text{h}}^5
        + 3 r_{\text{h}}^8 - 2\pi T r_{\text{h}}^9\big)\Big]\Bigg\}.
    \label{eq:Gibbs_5D}
\end{align}

Having established the thermodynamic framework, we now proceed to explore the phase structure of the five-dimensional charged regular AdS black hole in quasi-topological gravity. Accordingly, we plot both the \(P\)--\(v\) diagram and the \(G\)--\(P\) diagram, which together reveal the thermodynamic phase structure.

\begin{figure}[htbp]
\centering
\includegraphics[width=0.6\textwidth]{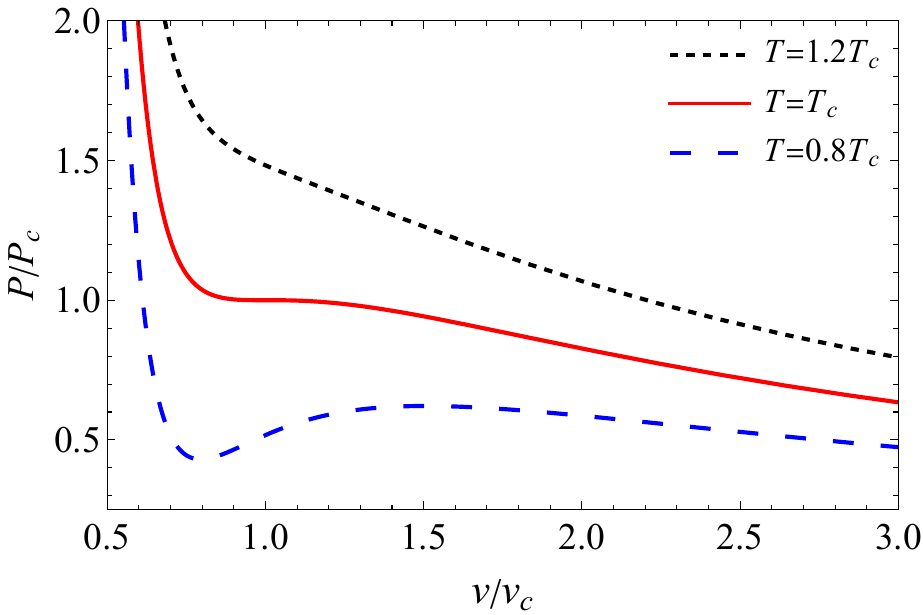}
\caption{Isotherms in the reduced \(P/P_{\mathrm{c}}\)–\(v/v_{\mathrm{c}}\) plane for five-dimensional charged regular AdS black holes in quasi-topological gravity, illustrating the characteristic van der Waals-like phase behavior. The parameters are fixed at \(q=1\) and \(b=1/2\) (\(\alpha=9/64\)).}
\label{fig:Pv}
\end{figure}

Figure~\ref{fig:Pv} illustrates the dependence of the thermodynamic pressure $P$ on the specific volume $v$ at various fixed temperatures. Below the critical temperature ($T<T_{\text{c}}$), the $P$–$v$ isotherms exhibit characteristic nonmonotonic behavior, signaling a first-order phase transition analogous to the liquid–gas transition of a van der Waals fluid. At the critical temperature ($T=T_{\text{c}}$), the local maximum and minimum merge into an inflection point, marking a second-order phase transition. Above the critical temperature ($T>T_{\text{c}}$), the isotherms become strictly monotonic, and no phase transition occurs.

\begin{figure}[htbp]
\centering
\includegraphics[width=0.6\textwidth]{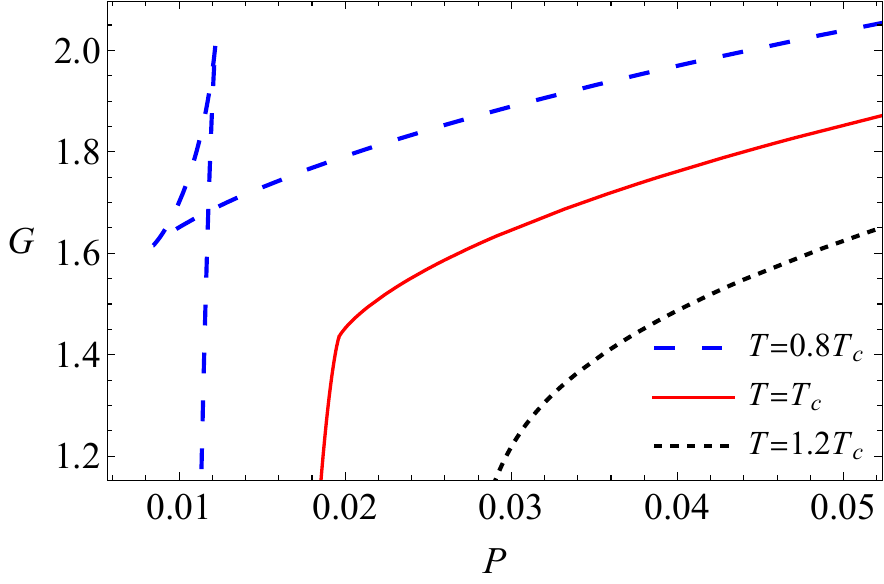}
\caption{Gibbs free energy $G$ as a function of pressure $P$ 
for five-dimensional charged regular AdS black holes in 
quasi-topological gravity at three representative temperatures: 
$T=0.8T_{\mathrm{c}}$, $T=T_{\mathrm{c}}$, and $T=1.2T_{\mathrm{c}}$. 
The characteristic swallowtail structure at the subcritical 
temperature signals a first-order phase transition between small 
and large black holes. It disappears at the critical temperature. 
The parameters are fixed at $q=1$ and $b=1/2$ ($\alpha=9/64$).}
\label{fig:GP}
\end{figure}

Figure~\ref{fig:GP} illustrates the Gibbs free energy $G$ as a function of the thermodynamic pressure $P$ at various fixed temperatures. Below the critical temperature ($T<T_{\text{c}}$), the $G$–$P$ curves exhibit a characteristic swallowtail structure, signaling a first-order phase transition between the small and large black hole phases. The three distinct branches correspond to small, intermediate, and large black holes, with the intermediate branch being thermodynamically unstable. The transition pressure is determined by the intersection of the small and large black hole branches, at which the two phases have equal Gibbs free energies. This phase structure is reminiscent of that observed in van der Waals fluids and Reissner–Nordstr\"om AdS black holes. At the critical temperature ($T=T_{\text{c}}$), the three branches merge at the critical point, where the swallowtail structure disappears and a second-order phase transition occurs. Above the critical temperature ($T>T_{\text{c}}$), no phase transition occurs.

\begin{figure}[htbp]
\centering
\includegraphics[width=0.6\textwidth]{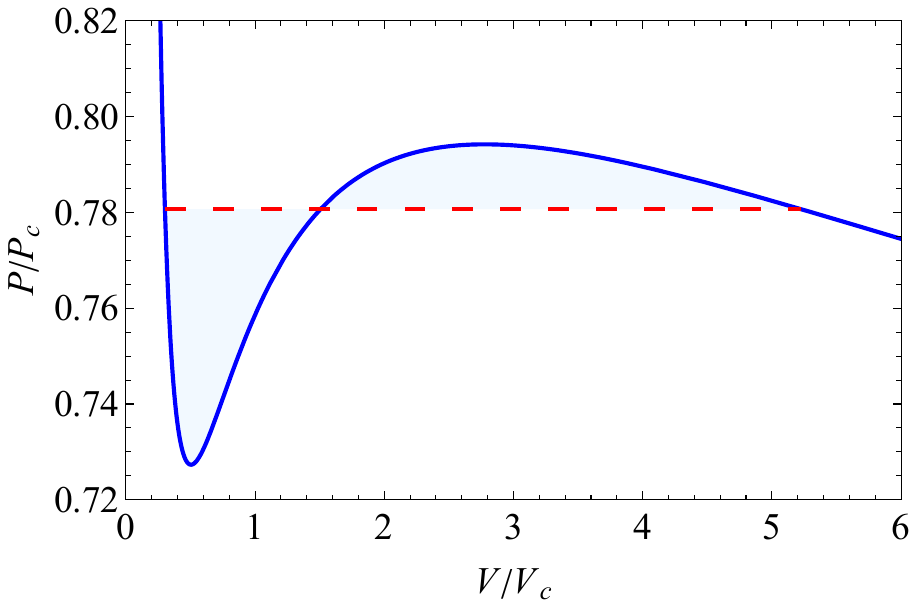}
\caption{Maxwell's equal-area construction in the reduced 
$P/P_{\mathrm{c}}$--$V/V_{\mathrm{c}}$ plane at a subcritical 
temperature $T=0.9T_{\mathrm{c}}$. The horizontal dashed line 
represents the coexistence pressure of the small and large black 
hole phases and divides the oscillatory isotherm into two regions 
of equal area. The parameters are fixed at $q=1$ and $b=1/2$ 
($\alpha=9/64$).}
\label{fig:EqualArea}
\end{figure}

For a first-order phase transition, the Gibbs free energies of the small and large black hole phases are equal,
\begin{equation}
G_{\text{SBH}} = G_{\text{LBH}}. \label{eq:coexistence_G}
\end{equation}
From the first law of black hole thermodynamics in the extended phase space, Eq.~\eqref{eq:1st_law}, the differential of the Gibbs free energy is obtained as
\begin{equation}
\mathrm{d}G = -S\,\mathrm{d}T + \Phi_{\text{EM}}\,\mathrm{d}Q + V\,\mathrm{d}P. \label{eq:dG}
\end{equation}
For an isothermal process $\left(\mathrm{d}T = 0\right)$ at fixed charge $\left(\mathrm{d}Q = 0\right)$, the differential of the Gibbs free energy reduces to
\begin{equation}
\mathrm{d}G = V\,\mathrm{d}P.
\end{equation}
Integrating the above expression along a closed isothermal loop and invoking the two-phase coexistence condition~\eqref{eq:coexistence_G}, we obtain
\begin{equation}
\oint \mathrm{d}G = \oint V\,\mathrm{d}P = 0. \label{eq:Maxwell}
\end{equation}
Equation~\eqref{eq:Maxwell} demonstrates that the two shaded regions in Fig.~\ref{fig:EqualArea} have equal areas, thereby establishing the validity of Maxwell’s equal-area law.

\begin{figure}[htbp]
\centering
\includegraphics[width=0.6\textwidth]{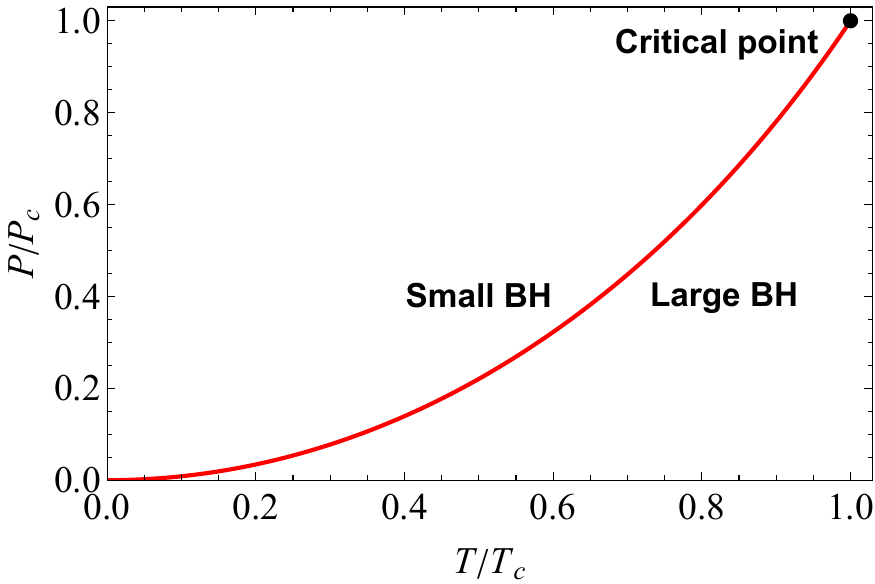}
\caption{Coexistence curve of the small/large black hole phase 
transition in the reduced $P/P_{\mathrm{c}}$--$T/T_{\mathrm{c}}$ 
plane for five-dimensional charged regular AdS black holes in 
quasi-topological gravity. The curve separates the thermodynamically 
preferred small and large black hole phases and terminates at the 
critical point, marked by a filled circle.}
\label{fig:Coexistence}
\end{figure}

At a first-order phase transition, the small and large black hole phases coexist in thermodynamic equilibrium, requiring equality of their temperatures, pressures, and Gibbs free energies, with the latter condition given by Eq.~\eqref{eq:coexistence_G}. Together with the equation of state, these three equilibrium conditions uniquely determine the coexistence curve, which can be obtained numerically. The resulting coexistence curve in the reduced \((P/P_{\text{c}},T/T_{\text{c}})\) plane is shown in Fig.~\ref{fig:Coexistence}. As illustrated in Fig.~\ref{fig:Coexistence}, the coexistence curve delineates the first-order phase transition line along which the small and large black hole phases coexist in thermodynamic equilibrium. This curve terminates at the critical point \((P/P_{\text{c}}, T/T_{\text{c}})=(1,1)\), where the phase transition becomes second order.
The coexistence curve collects the thermodynamic states at which the small and large black hole phases coexist in equilibrium. For a fixed pressure or temperature below the critical point, crossing the coexistence curve triggers a first-order small--large black hole phase transition. The coexistence curve closely resembles those of the van der Waals fluid and Reissner–Nordstr\"om AdS black holes.

In summary, the five-dimensional charged regular AdS black hole in quasi-topological gravity exhibits a characteristic van der Waals-like phase structure, featuring a first-order phase transition between small and large black holes below the critical temperature and terminating at a second-order critical point. This phase structure is manifested in the nonmonotonic behavior of the $P$–$v$ isotherms, the characteristic swallowtail structure of the Gibbs free energy, and the corresponding coexistence curve.

\section{Lyapunov exponent and black hole phase transitions}
\label{sec:lyapunov}

As emphasized above, black holes are fascinating systems that exhibit both rich thermodynamic behavior and strong-field gravitational effects. In this section, we investigate test particle dynamics in the spacetime of charged regular AdS black holes in quasi-topological gravity. In particular, we explore the Lyapunov exponent associated with null geodesics as a dynamical probe of black hole thermodynamic phase transitions and examine the validity of the chaos bound.

\subsection{Unstable circular photon orbits of massless particles}

The motion of massless test particles in a static, spherically symmetric black hole spacetime is governed by the null geodesic equation, which can be derived from the Lagrangian. In five-dimensional spacetime, the Lagrangian for the motion of massless particles takes the form
\begin{align}
    \mathcal{L} &= \frac{1}{2} g_{\mu\nu} \dot{x}^{\mu} \dot{x}^{\nu} \nonumber \\
    &= \frac{1}{2} \left[ -f(r) \dot{t}^{2} + \frac{1}{f(r)} \dot{r}^{2}
    + r^{2} \bigl( \dot{\theta}_{1}^{2} + \sin^{2}\theta_{1}\,\dot{\theta}_{2}^{2}
    + \sin^{2}\theta_{1}\,\sin^{2}\theta_{2}\,\dot{\varphi}^{2} \bigr) \right],
    \label{eq:lagrangian_5d}
\end{align}
where the dot denotes differentiation with respect to the affine parameter. Based on spherical symmetry, we restrict the particle’s motion to the equatorial plane by setting all angular coordinates except \(\phi\) to \(\pi/2\). Under this convention, the Lagrangian reduces to
\begin{align}
    \mathcal{L} = \frac{1}{2}\left[ -f(r) \dot{t}^{2} + \frac{1}{f(r)} \dot{r}^{2} + r^{2} \dot{\varphi}^{2} \right].
    \label{eq:lagrangian_equatorial}
\end{align}
Since the spacetime is static and spherically symmetric, the energy $E$ and angular momentum $L$ of massless particles are conserved:
\begin{align}
    E =-\frac{\partial \mathcal{L} }{\partial \dot{t}} =f(r)\,\dot{t}, \qquad L =\frac{\partial \mathcal{L} }{\partial \dot{\varphi}}= r^{2} \dot{\varphi}.
    \label{eq:conserved_quantities}
\end{align}
Using Eq.~\eqref{eq:conserved_quantities} and imposing the null geodesic condition \(\mathcal{L}=0\), we obtain the radial equation of motion
\begin{align}
    \dot{r}^{2} + V_{\text{eff}}(r) = E^{2},
    \label{eq:radial_eq}
\end{align}
where the effective potential governing the radial motion of massless particles is given by
\begin{align}
    V_{\text{eff}}(r) = f(r)\,\frac{L^{2}}{r^{2}}.
    \label{eq:Veff_massless}
\end{align}
The unstable circular photon orbits satisfy the following conditions:
\begin{align}
    V_{\text{eff}}'(r_{\text{c}}) = 0, \qquad V_{\text{eff}}''(r_{\text{c}}) < 0,
    \label{eq:circular_conditions}
\end{align}
where $r_{\text{c}}$ denotes the radius of the unstable circular photon orbit. From Eqs.~\eqref{eq:Veff_massless} and \eqref{eq:circular_conditions}, the condition for the existence of an unstable circular orbit for massless particles simplifies to
\begin{align}
    2 f(r_{\text{c}}) - r_{\text{c}} f'(r_{\text{c}}) = 0.
    \label{eq:null_circular}
\end{align}
Equation~\eqref{eq:null_circular} shows that the unstable circular photon orbits are determined entirely by the spacetime geometry and are independent of the particles' parameters. Consequently, for a given metric function \(f(r)\), the photon sphere radius can be determined by solving Eq.~(\ref{eq:null_circular}).

\subsection{Lyapunov exponent and black hole phase transitions}

The Lyapunov exponent provides a fundamental measure of the sensitivity of a dynamical system to perturbations in its initial conditions, quantifying the average exponential rate at which initially nearby trajectories diverge or converge over time~\cite{Cardoso_2009}. In this subsection, we focus on the Lyapunov exponent associated with unstable circular null geodesics and investigate its connection with the thermodynamic phase transitions of charged regular AdS black holes in quasi-topological gravity.
\begin{figure}[htbp]
\centering
\includegraphics[width=0.6\textwidth]{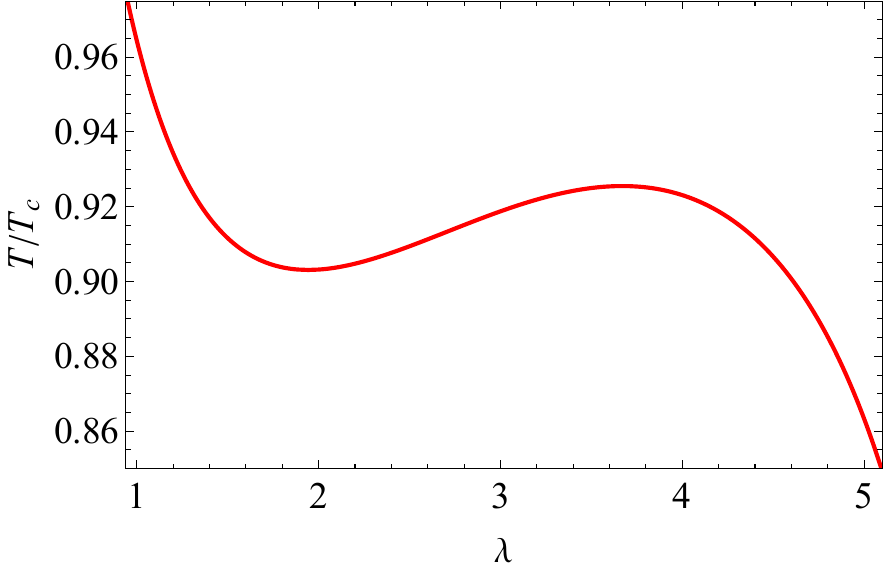}
\caption{Reduced temperature $T/T_{\mathrm{c}}$ as a function of 
the Lyapunov exponent $\lambda$ associated with unstable circular 
null geodesics in five-dimensional charged regular AdS black holes 
in quasi-topological gravity. The curve is obtained at a fixed 
subcritical pressure $P=0.8P_{\mathrm{c}}$, with $q=1$ and $b=1/2$ 
($\alpha=9/64$).}
\label{fig:Tl}
\end{figure}

For massless particles on unstable circular orbits, the Lyapunov exponent can be derived from the radial equation of motion and takes the form~\cite{Cardoso_2009}
\begin{align}
    \lambda = \sqrt{-\frac{f(r_{\text{c}})\,r_{\text{c}}^{2}}{2L^{2}}\,V_{\text{eff}}''(r_{\text{c}})},
    \label{eq:lyapunov_massless}
\end{align}
where $r_{\text{c}}$ is the photon sphere radius, determined by the condition in Eq.~\eqref{eq:null_circular}. Substituting the explicit form of the effective potential~\eqref{eq:Veff_massless} and using the unstable circular photon orbit condition~\eqref{eq:null_circular}, the Lyapunov exponent simplifies to
\begin{align}
    \lambda &= \sqrt{-\frac{f(r_{\text{c}})\,r_{\text{c}}^{2}}{2L^{2}} \cdot L^{2}\left[ \frac{f''(r_{\text{c}})}{r_{\text{c}}^{2}} - \frac{4f'(r_{\text{c}})}{r_{\text{c}}^{3}} + \frac{6f(r_{\text{c}})}{r_{\text{c}}^{4}} \right]} \nonumber \\
    &= \sqrt{\frac{f(r_{\text{c}})}{2}\left[ \frac{2f(r_{\text{c}})}{r_{\text{c}}^{2}} - f''(r_{\text{c}}) \right]}.
    \label{eq:lyapunov_L_cancel}
\end{align}
Equation~(\ref{eq:lyapunov_L_cancel}) reveals that, for massless particles, the Lyapunov exponent is determined entirely by the metric function $f(r)$ and its derivatives evaluated at the photon sphere radius $r_c$, with no dependence on the particle's angular momentum $L$. This property contrasts with the massive particle case, in which the Lyapunov exponent retains an implicit dependence on the angular momentum $L$ through the radius of the circular orbit~\cite{Xie_2025}. The Lyapunov exponent associated with unstable circular null geodesics thus constitutes an intrinsic characteristic of the spacetime geometry, independent of the particle's parameters, making it a valuable probe of black hole physics in the strong-field regime.

To elucidate the connection between the Lyapunov exponent and black hole thermodynamic phase transitions, we examine the temperature dependence of the Lyapunov exponent $\lambda$ for the five-dimensional charged regular AdS black hole at a fixed subcritical pressure of $P=0.8P_{\text{c}}$. As illustrated in Fig.~\ref{fig:Tl}, the Lyapunov exponent exhibits a characteristic nonmonotonic structure in the vicinity of the phase transition temperature. This suggests that the Lyapunov exponent might encode information about the thermodynamic phase transitions of black holes.

\subsection{Order parameter and critical exponent}

\begin{figure}[htbp]
\centering
\includegraphics[width=0.6\textwidth]{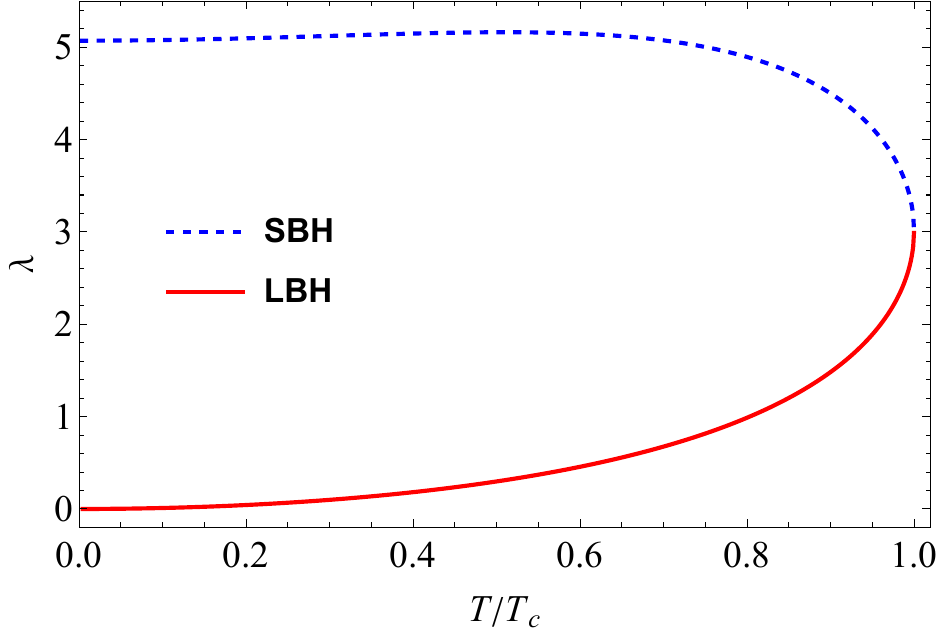}
\caption{Lyapunov exponents $\lambda$ associated with the coexisting 
small and large black hole phases as functions of the reduced 
temperature $T/T_{\mathrm{c}}$ for five-dimensional charged regular 
AdS black holes in quasi-topological gravity. The two branches 
merge at the critical temperature, where the distinction between 
the two phases vanishes. The parameters are fixed at $q=1$ and 
$b=1/2$ ($\alpha=9/64$).}
\label{fig:lT}
\end{figure}

The characteristic behavior of the Lyapunov exponent across the phase transition suggests that it may serve as a sensitive dynamical probe of black hole thermodynamic phase structure. 
To gain further insight into the dynamical behavior of the black hole during the phase transition, we examine the evolution of the Lyapunov exponent along the coexistence curve of the small–large black hole phase transition. The results for the five-dimensional case are shown in Fig.~\ref{fig:lT}. As illustrated in the figure, the Lyapunov exponent of the small black hole phase increases slowly with temperature, reaches a maximum, and then decreases slightly, whereas that of the large black hole phase increases monotonically. At the critical temperature, the Lyapunov exponents of the two phases coincide.

The behavior of the Lyapunov exponents for the small and large black holes suggests that their difference may serve as an order parameter characterizing the phase transition. To examine this possibility, we compute the difference in the Lyapunov exponents between the small and large black hole phases along the coexistence curve:
\begin{equation}
    \Delta\lambda \equiv \lambda_{\text{SBH}} - \lambda_{\text{LBH}}.
    \label{eq:Delta_lambda}
\end{equation}

\begin{figure}[htbp]
\centering
\includegraphics[width=0.6\textwidth]{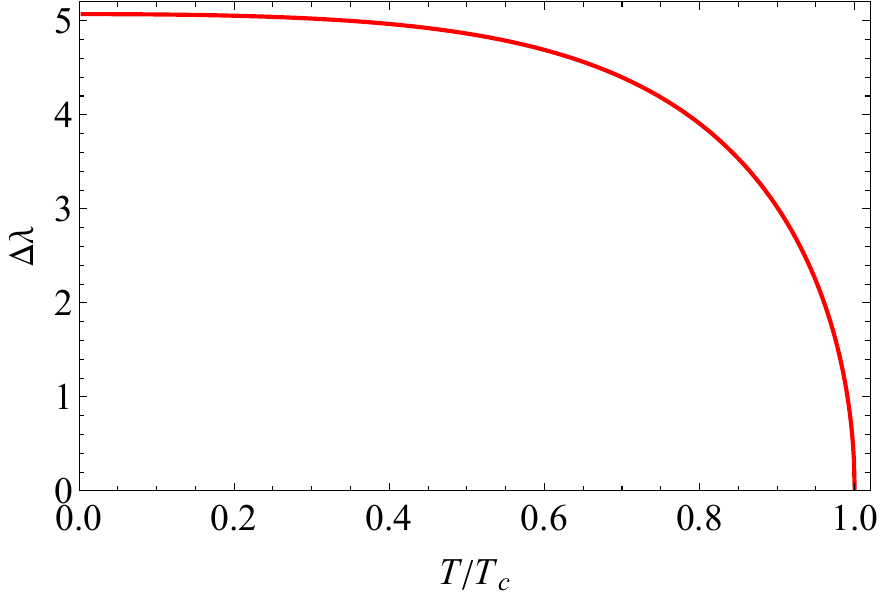}
\caption{The difference in Lyapunov exponents $\Delta\lambda$ between the small and large black hole phases as a function of the reduced temperature $T/T_{\text{c}}$ along the coexistence curve for five-dimensional charged regular AdS black holes. Parameters are set to \(q = 1\) and \(b = 1/2\)~(\(\alpha=9/64\)).}
\label{fig:dlT}
\end{figure}

The corresponding result is shown in Fig.~\ref{fig:dlT}.
We find that along the coexistence curve, $\Delta\lambda$ is nonzero and decreases monotonically as the temperature increases.
\begin{figure}[htbp]
\centering
\includegraphics[width=0.6\textwidth]{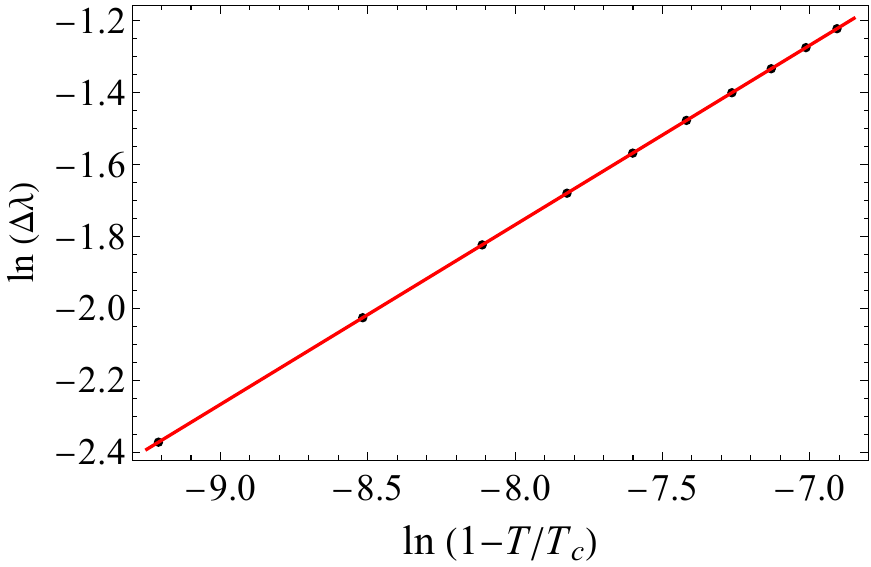}
\caption{Critical behavior of the difference between the two orbital Lyapunov exponents $\Delta \lambda$ for five-dimensional charged regular AdS black holes in quasi-topological gravity. Parameters are set to \(q = 1\) and \(b = 1/2\)~(\(\alpha=9/64\)).}
\label{fig:fit}
\end{figure}
At the critical point, $\Delta\lambda$ vanishes, as expected for an order parameter. Near the critical point, it is expected to exhibit the power-law scaling behavior:
\begin{align}
    \Delta\lambda \sim \left(1 - \frac{T}{T_{\text{c}}}\right)^{\beta},
    \label{eq:scaling}
\end{align}
where $\beta$ is the critical exponent. Taking the natural logarithm of both sides of Eq.~\eqref{eq:scaling} yields
\begin{equation}
    \ln(\Delta\lambda)\sim \beta\,\ln\!\left(1 - \frac{T}{T_{\text{c}}}\right).
    \label{eq:log_scaling}
\end{equation}

To extract the critical exponent \(\beta\), we plot \(\ln(\Delta\lambda)\) as a function of \(\ln(1-T/T_{\mathrm c})\) for the five-dimensional charged regular AdS black hole in Fig.~\ref{fig:fit}. The nearly linear behavior confirms the power-law scaling of \(\Delta\lambda\) in the vicinity of the critical point. From the slope of the fitted line, we obtain
\begin{equation}
    \beta = 0.4996,
    \label{eq:beta_value}
\end{equation}
which is in excellent agreement with the mean-field prediction \(\beta=1/2\) [65]. This result demonstrates that the discontinuity in the Lyapunov exponent exhibits mean-field critical scaling, further supporting its role as an order parameter for characterizing black hole thermodynamic phase transitions.

\subsection{Chaos bound and its violation}
\label{sec:chaosbound}

The Lyapunov exponent characterizes the exponential rate at which initially nearby trajectories in phase space diverge or converge. In the context of quantum chaos and the AdS/CFT correspondence, an upper bound on the rate of chaotic growth in thermal quantum systems with gravitational duals was conjectured in Ref.~\cite{Maldacena:2015waa}. In natural units with $\hbar=k_{\mathrm{B}}=1$, this bound takes the form
\begin{equation}
    \lambda \leq 2\pi T.
    \label{eq:MSS_bound}
\end{equation}
For particle dynamics in the vicinity of a black hole horizon, an analogous bound has been formulated in terms of the surface gravity $\kappa$ as $\lambda \leq \kappa$, where $\kappa=2\pi T$~\cite{Hashimoto_2017}. To quantify the extent to which the Lyapunov exponent respects or violates the chaos bound, we introduce the quantity
\begin{equation}
    \chi \equiv \lambda-2\pi T.
    \label{eq:chi_def}
\end{equation}
The chaos bound is respected for $\chi\leq 0$ and violated for $\chi>0$, with $\chi=0$ corresponding to its saturation. Throughout the following numerical analysis, we fix $q=1$ and $b=1/2$, corresponding to $\alpha=9/64$.

\begin{figure}[htbp]
\centering
\includegraphics[width=0.6\textwidth]{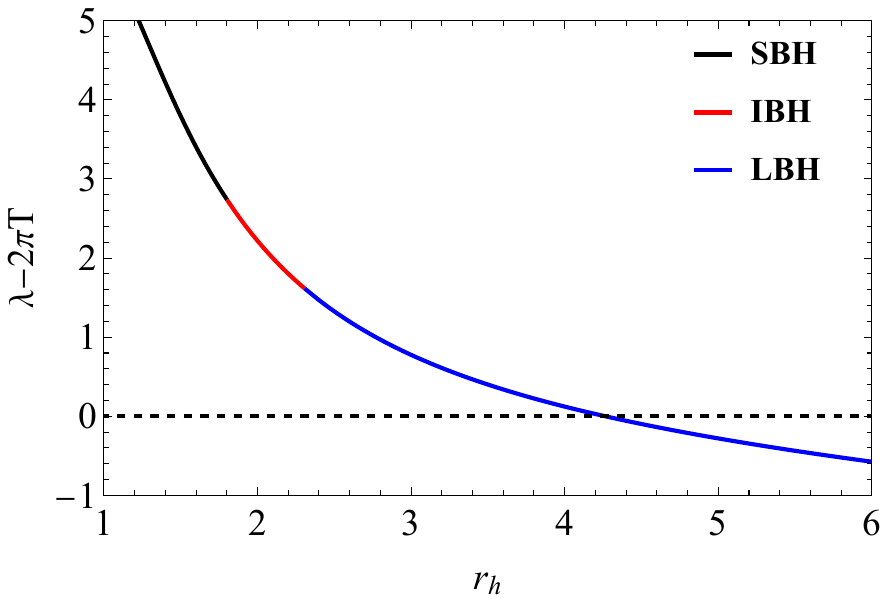}
\caption{The difference $\chi=\lambda-2\pi T$ as a function of the event horizon $r_{\text{h}}$ at $P=0.9P_{\text{c}}$. The black, red, and blue curves correspond to the small, intermediate, and large black hole branches, respectively. Parameters are set to $q=1$ and $b=1/2$ ($\alpha=9/64$).}
\label{fig:chaos09}
\end{figure}

We first consider the subcritical pressure $P=0.9P_{\text{c}}$, at which there is a first-order small-large black hole phase transition. The behavior of $\chi$ as a function of the event horizon radius $r_{\text{h}}$ is illustrated in Fig.~\ref{fig:chaos09}, where the black, red, and blue curves represent the small, intermediate, and large black hole branches, respectively. As discussed in Sec.~\ref{Sec:phase transition}, the small and large black hole branches are locally thermodynamically stable, whereas the intermediate branch is unstable. For sufficiently small horizon radii, $\chi$ is positive and decreases monotonically with increasing $r_{\text{h}}$. It vanishes at
\begin{equation}
    r_{\text{h}}=4.265,\qquad T=1.089T_{\text{c}},
    \label{eq:threshold_09}
\end{equation}
and becomes negative as the horizon radius increases further.
These results indicate that the chaos bound is violated for sufficiently small horizon radii, saturated at the threshold specified by Eq.~\eqref{eq:threshold_09}, and respected for larger horizon radii. Interestingly, whereas previous work reported violations of the chaos bound in thermodynamically stable black hole phases~\cite{Lei:2024qpu}, our findings reveal that such violations can also occur in the thermodynamically unstable intermediate black hole phase.

We next consider the critical pressure \(P=P_{\mathrm c}\), for which the behavior of \(\chi\) is presented in Fig. 10. The resulting curve exhibits a qualitative behavior similar to that observed at subcritical pressure: \(\chi\) is positive for sufficiently small horizon radii, decreases monotonically with increasing \(r_{\mathrm h}\), and eventually crosses zero at
\begin{equation}
    r_{\text{h}}=4.146,\qquad T=1.161T_{\text{c}}.
    \label{eq:threshold_10}
\end{equation}
This result demonstrates that violations of the chaos bound persist at the critical pressure, with the bound being saturated at the above threshold and respected for larger horizon radii.

\begin{figure}[htbp]
\centering
\includegraphics[width=0.6\textwidth]{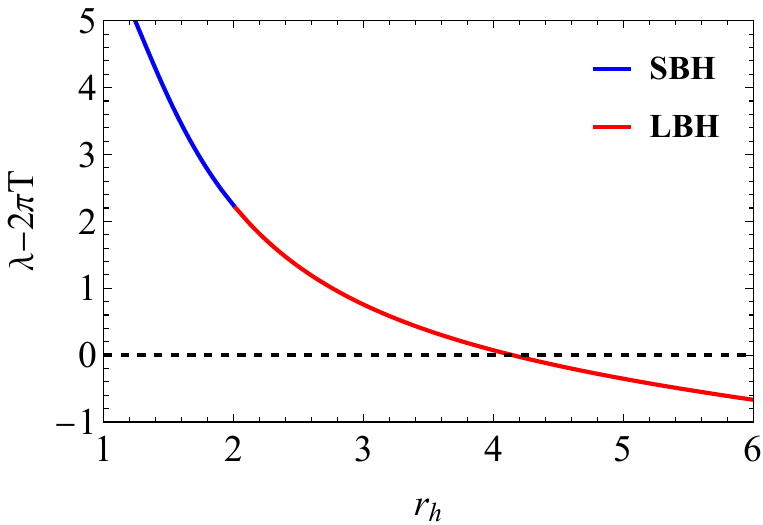}
\caption{The difference $\chi=\lambda-2\pi T$ as a function of the event horizon $r_{\text{h}}$ at $P=P_{\text{c}}$. The blue and red curves denote the small and large black hole branches. Parameters are $q=1$ and $b=1/2$ ($\alpha=9/64$).}
\label{fig:chaos10}
\end{figure}

Finally, we consider the supercritical pressure \(P=1.1P_{\mathrm c}\), at which the distinction between the small and large black hole phases disappears and no thermodynamic phase transition occurs. As illustrated in Fig. 11, \(\chi\) remains positive for sufficiently small horizon radii, decreases monotonically with increasing \(r_{\mathrm h}\), and vanishes at
\begin{equation}
    r_{\text{h}}=4.040,\qquad T=1.2305T_{\text{c}}.
    \label{eq:threshold_11}
\end{equation}
The chaos bound is saturated at this threshold and respected for larger horizon radii. These findings demonstrate that violation of the chaos bound is not contingent upon the existence of a thermodynamic phase transition and persists even in the supercritical regime.

\begin{figure}[htbp]
\centering
\includegraphics[width=0.6\textwidth]{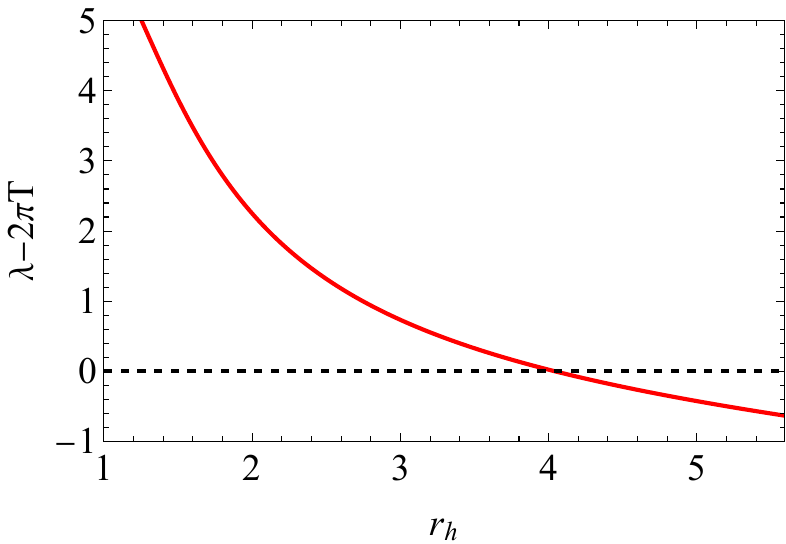}
\caption{The difference $\chi=\lambda-2\pi T$ as a function of the event horizon $r_{\text{h}}$ at $P=1.1P_{\text{c}}$. Parameters are $q=1$ and $b=1/2$ ($\alpha=9/64$).}
\label{fig:chaos11}
\end{figure}

Comparing Figs.~\ref{fig:chaos09}, \ref{fig:chaos10} and~\ref{fig:chaos11}, the three curves exhibit a similar monotonic decrease with the increase of the horizon radius $r_{\text{h}}$. For all three pressures, the transition from violation to nonviolation occurs at a large event horizon. As the pressure increases from $0.9P_{\text{c}}$ to $1.1P_{\text{c}}$, the threshold radius decreases monotonically from $4.265$ to $4.040$, while the corresponding temperature increases from $1.089T_{\text{c}}$ to $1.2305T_{\text{c}}$. Higher pressure therefore shifts the onset of the violation to a smaller event horizon and a higher temperature. The violation of the chaos bound is independent of the presence and the order of any phase transition.

In the present model, the condition \(\chi\leq 0\) is satisfied only in the thermodynamically stable large black hole phase, whereas violations of the chaos bound extend to the unstable intermediate black hole phase. This behavior contrasts with that reported for \(D\)-dimensional Reissner–Nordstr\"om black holes, where violations of the chaos bound were found to occur exclusively in the thermodynamically stable small black hole phase~\cite{Lei:2024qpu}. It also differs from the ModMax AdS black hole, where the violation occurred again in the thermodynamically stable small black hole branch, both with and without a thermodynamic phase transition~\cite{Bezboruah:2025udi}. In the five-dimensional regular black hole considered here, the region of chaos-bound violation extends across the thermodynamically unstable intermediate phase and terminates within the large black hole branch. This distinctive behavior suggests that the higher-curvature corrections responsible for spacetime regularity may significantly influence the interplay between orbital instability and thermodynamic stability.

\section{Discussion and Conclusions}
\label{sec:conclusion}

In this paper, we investigated the relationship between the thermodynamic phase transitions and the Lyapunov exponents of static, spherically symmetric, charged regular AdS black holes in five-dimensional quasi-topological gravity. The results indicate that the Lyapunov exponents associated with massless particles can serve as a probe of black hole phase transitions. First, we investigated the thermodynamic properties of five-dimensional charged regular AdS black holes in quasi-topological gravity. We found that below the critical temperature the black hole exhibits a first-order phase transition, characterized by the non-monotonic behavior of the $P$--$v$ diagram and the swallowtail structure of the Gibbs free energy, while at the critical point a second-order phase transition occurs. These features closely resemble the characteristic thermodynamic behavior of van der Waals fluids and Reissner–Nordstr\"om AdS black holes.

By examining the temperature dependence of the Lyapunov exponent along isobars, we find that it exhibits a characteristic nonmonotonic behavior in the subcritical regime and undergoes a discontinuous jump across the first-order small–large black hole phase transition. These features highlight the close connection between orbital instability and black hole thermodynamics, establishing the Lyapunov exponent as a promising dynamical probe of black hole phase transitions.
Motivated by this observation, we further investigated the difference between the Lyapunov exponents of the two coexisting phases. This difference gradually approaches zero along the coexistence curve and vanishes at the critical point, thereby providing a natural order parameter for the small-large black hole phase transition. Through numerical fitting, we calculated the associated critical exponent, $\beta \simeq 1/2$, in agreement with mean-field critical behavior of the van der Waals fluid and the Reissner–Nordstr\"om AdS black hole.

We further examined whether the Lyapunov exponent associated with unstable circular null geodesics satisfies the chaos bound \(\lambda\leq 2\pi T\). For all three pressures considered, the bound is violated at small horizon radii but restored as the horizon radius increases. Such violations persist in the subcritical, critical, and supercritical regimes, indicating that they are not contingent upon the existence of thermodynamic phase transitions. As the pressure increases, the threshold for saturating the bound shifts toward smaller horizon radii and higher temperatures. Notably, in the subcritical regime, violations extend beyond the thermodynamically stable small black hole branch to the unstable intermediate branch, in contrast to previous findings for Reissner–Nordstr\"om and ModMax AdS black holes, where they occur predominantly in the stable small black hole phase. We emphasize, however, that the photon-sphere Lyapunov exponent characterizes the local dynamical instability of classical geodesics rather than the quantum chaotic growth rate defined through out-of-time-order correlators.

The Lyapunov exponent provides a fundamental measure of dynamical instability by quantifying the exponential sensitivity of trajectories to small perturbations. Our findings demonstrate that the Lyapunov exponent associated with unstable circular null geodesics also serves as a sensitive dynamical probe of black hole thermodynamic phase transitions. A natural extension of this work is to investigate whether similar behavior emerges in timelike geodesics. Beyond the Lyapunov exponent, other strong-field observables, such as the photon sphere radius and quasinormal mode frequencies, offer promising avenues for probing black hole phase transitions. It would be particularly interesting to explore whether suitable quantities derived from these observables exhibit universal critical behavior. Such investigations may deepen our understanding of the interplay between black hole dynamics and thermodynamics and reveal universal dynamical signatures of black hole critical phenomena.

\acknowledgments

This work was supported by the National Natural Science Foundation of China (Grants No. 12475056, No. 12305065, and No. 12247101, No. 12547103), the Scientific Research Start-up Fund of Hainan University (Grant No. XJ2600003023), the 111 Project (Grant No. B20063), the Fundamental Research Funds for the Central Universities (Grant No. lzujbky-2025-jdzx07), and Natural Science Foundation of Gansu Province (No. 22JR5RA389, No. 25JRRA799).


\begin{thebibliography}{10}

\bibitem{Witten:2024upt}
E.~Witten, \emph{{Introduction to black hole thermodynamics}}, \href{https://doi.org/10.1140/epjp/s13360-025-06288-y}{\emph{Eur. Phys. J. Plus} {\bfseries 140} (2025) 430} [\href{https://arxiv.org/abs/2412.16795}{{\ttfamily 2412.16795}}].

\bibitem{Padmanabhan_2010}
T.~Padmanabhan, \emph{{Thermodynamical Aspects of Gravity: New insights}}, \href{https://doi.org/10.1088/0034-4885/73/4/046901}{\emph{Rept. Prog. Phys.} {\bfseries 73} (2010) 046901} [\href{https://arxiv.org/abs/0911.5004}{{\ttfamily 0911.5004}}].

\bibitem{Bardeen1973}
J.M.~Bardeen, B.~Carter and S.W.~Hawking, \emph{{The Four laws of black hole mechanics}}, \href{https://doi.org/10.1007/BF01645742}{\emph{Commun. Math. Phys.} {\bfseries 31} (1973) 161}.

\bibitem{Bekenstein1972}
J.D.~Bekenstein, \emph{{Black holes and the second law}}, \href{https://doi.org/10.1007/BF02757029}{\emph{Lett. Nuovo Cim.} {\bfseries 4} (1972) 737}.

\bibitem{PhysRevLett.26.1344}
S.W.~Hawking, \emph{{Gravitational radiation from colliding black holes}}, \href{https://doi.org/10.1103/PhysRevLett.26.1344}{\emph{Phys. Rev. Lett.} {\bfseries 26} (1971) 1344}.

\bibitem{PhysRevD.9.3292}
J.D.~Bekenstein, \emph{{Generalized second law of thermodynamics in black hole physics}}, \href{https://doi.org/10.1103/PhysRevD.9.3292}{\emph{Phys. Rev. D} {\bfseries 9} (1974) 3292}.

\bibitem{PhysRevD.7.2333}
J.D.~Bekenstein, \emph{{Black holes and entropy}}, \href{https://doi.org/10.1103/PhysRevD.7.2333}{\emph{Phys. Rev. D} {\bfseries 7} (1973) 2333}.

\bibitem{Maldacena:1997re}
J.M.~Maldacena, \emph{{The Large $N$ limit of superconformal field theories and supergravity}}, \href{https://doi.org/10.4310/ATMP.1998.v2.n2.a1}{\emph{Adv. Theor. Math. Phys.} {\bfseries 2} (1998) 231} [\href{https://arxiv.org/abs/hep-th/9711200}{{\ttfamily hep-th/9711200}}].

\bibitem{Witten:1998qj}
E.~Witten, \emph{{Anti de Sitter space and holography}}, \href{https://doi.org/10.4310/ATMP.1998.v2.n2.a2}{\emph{Adv. Theor. Math. Phys.} {\bfseries 2} (1998) 253} [\href{https://arxiv.org/abs/hep-th/9802150}{{\ttfamily hep-th/9802150}}].

\bibitem{Hawking:1982dh}
S.W.~Hawking and D.N.~Page, \emph{{Thermodynamics of Black Holes in anti-De Sitter Space}}, \href{https://doi.org/10.1007/BF01208266}{\emph{Commun. Math. Phys.} {\bfseries 87} (1983) 577}.

\bibitem{Witten:1998zw}
E.~Witten, \emph{{Anti-de Sitter space, thermal phase transition, and confinement in gauge theories}}, \href{https://doi.org/10.4310/ATMP.1998.v2.n3.a3}{\emph{Adv. Theor. Math. Phys.} {\bfseries 2} (1998) 505} [\href{https://arxiv.org/abs/hep-th/9803131}{{\ttfamily hep-th/9803131}}].

\bibitem{Chamblin:1999tk}
A.~Chamblin, R.~Emparan, C.V.~Johnson and R.C.~Myers, \emph{{Charged AdS black holes and catastrophic holography}}, \href{https://doi.org/10.1103/PhysRevD.60.064018}{\emph{Phys. Rev. D} {\bfseries 60} (1999) 064018} [\href{https://arxiv.org/abs/hep-th/9902170}{{\ttfamily hep-th/9902170}}].

\bibitem{Chamblin:1999hg}
A.~Chamblin, R.~Emparan, C.V.~Johnson and R.C.~Myers, \emph{{Holography, thermodynamics and fluctuations of charged AdS black holes}}, \href{https://doi.org/10.1103/PhysRevD.60.104026}{\emph{Phys. Rev. D} {\bfseries 60} (1999) 104026} [\href{https://arxiv.org/abs/hep-th/9904197}{{\ttfamily hep-th/9904197}}].

\bibitem{Kastor_2009}
D.~Kastor, S.~Ray and J.~Traschen, \emph{{Enthalpy and the Mechanics of AdS Black Holes}}, \href{https://doi.org/10.1088/0264-9381/26/19/195011}{\emph{Class. Quant. Grav.} {\bfseries 26} (2009) 195011} [\href{https://arxiv.org/abs/0904.2765}{{\ttfamily 0904.2765}}].

\bibitem{Xiao:2023lap}
Y.~Xiao, Y.~Tian and Y.-X.~Liu, \emph{{Extended Black Hole Thermodynamics from Extended Iyer-Wald Formalism}}, \href{https://doi.org/10.1103/PhysRevLett.132.021401}{\emph{Phys. Rev. Lett.} {\bfseries 132} (2024) 021401} [\href{https://arxiv.org/abs/2308.12630}{{\ttfamily 2308.12630}}].

\bibitem{Xiao:2025gle}
Y.~Xiao, Y.-X.~Liu, Y.~Tian and H.~Zhang, \emph{{Explicit and covariant formula for thermodynamic volume in extended black hole thermodynamics}}, \href{https://doi.org/10.1007/s11433-026-3013-0}{\emph{Sci. China Phys. Mech. Astron.} {\bfseries 69} (2026) 290414} [\href{https://arxiv.org/abs/2512.01916}{{\ttfamily 2512.01916}}].

\bibitem{Kubiz_k_2012}
D.~Kubiznak and R.B.~Mann, \emph{{P-V criticality of charged AdS black holes}}, \href{https://doi.org/10.1007/JHEP07(2012)033}{\emph{JHEP} {\bfseries 07} (2012) 033} [\href{https://arxiv.org/abs/1205.0559}{{\ttfamily 1205.0559}}].

\bibitem{Cai_2013}
R.-G.~Cai, L.-M.~Cao, L.~Li and R.-Q.~Yang, \emph{{P-V criticality in the extended phase space of Gauss-Bonnet black holes in AdS space}}, \href{https://doi.org/10.1007/JHEP09(2013)005}{\emph{JHEP} {\bfseries 09} (2013) 005} [\href{https://arxiv.org/abs/1306.6233}{{\ttfamily 1306.6233}}].

\bibitem{Cheng_2016}
P.~Cheng, S.-W.~Wei and Y.-X.~Liu, \emph{{Critical phenomena in the extended phase space of Kerr-Newman-AdS black holes}}, \href{https://doi.org/10.1103/PhysRevD.94.024025}{\emph{Phys. Rev. D} {\bfseries 94} (2016) 024025} [\href{https://arxiv.org/abs/1603.08694}{{\ttfamily 1603.08694}}].

\bibitem{Cheng:2024hxh}
P.~Cheng, Y.-X.~Liu and S.-W.~Wei, \emph{{Black hole thermodynamics from an ensemble-averaged theory}}, \href{https://doi.org/10.1103/PhysRevD.111.L041503}{\emph{Phys. Rev. D} {\bfseries 111} (2025) L041503} [\href{https://arxiv.org/abs/2408.09500}{{\ttfamily 2408.09500}}].

\bibitem{Cheng:2024efw}
P.~Cheng, J.~Pan, H.~Xu and S.-J.~Yang, \emph{{Thermodynamics of the Kerr-AdS black hole from an ensemble-averaged theory}}, \href{https://doi.org/10.1140/epjc/s10052-025-14155-4}{\emph{Eur. Phys. J. C} {\bfseries 85} (2025) 423} [\href{https://arxiv.org/abs/2410.23006}{{\ttfamily 2410.23006}}].

\bibitem{Yang:2021ljn}
S.-J.~Yang, R.~Zhou, S.-W.~Wei and Y.-X.~Liu, \emph{{Kinetics of a phase transition for a Kerr-AdS black hole on the free-energy landscape}}, \href{https://doi.org/10.1103/PhysRevD.105.084030}{\emph{Phys. Rev. D} {\bfseries 105} (2022) 084030} [\href{https://arxiv.org/abs/2105.00491}{{\ttfamily 2105.00491}}].

\bibitem{Altamirano_2013}
N.~Altamirano, D.~Kubiznak and R.B.~Mann, \emph{{Reentrant phase transitions in rotating anti{\textendash}de Sitter black holes}}, \href{https://doi.org/10.1103/PhysRevD.88.101502}{\emph{Phys. Rev. D} {\bfseries 88} (2013) 101502} [\href{https://arxiv.org/abs/1306.5756}{{\ttfamily 1306.5756}}].

\bibitem{Altamirano_2014}
N.~Altamirano, D.~Kubiz{\v{n}}{\'a}k, R.B.~Mann and Z.~Sherkatghanad, \emph{{Kerr-AdS analogue of triple point and solid/liquid/gas phase transition}}, \href{https://doi.org/10.1088/0264-9381/31/4/042001}{\emph{Class. Quant. Grav.} {\bfseries 31} (2014) 042001} [\href{https://arxiv.org/abs/1308.2672}{{\ttfamily 1308.2672}}].

\bibitem{Wei_2014}
S.-W.~Wei and Y.-X.~Liu, \emph{{Triple points and phase diagrams in the extended phase space of charged Gauss-Bonnet black holes in AdS space}}, \href{https://doi.org/10.1103/PhysRevD.90.044057}{\emph{Phys. Rev. D} {\bfseries 90} (2014) 044057} [\href{https://arxiv.org/abs/1402.2837}{{\ttfamily 1402.2837}}].

\bibitem{Frassino_2014}
A.M.~Frassino, D.~Kubiznak, R.B.~Mann and F.~Simovic, \emph{{Multiple Reentrant Phase Transitions and Triple Points in Lovelock Thermodynamics}}, \href{https://doi.org/10.1007/JHEP09(2014)080}{\emph{JHEP} {\bfseries 09} (2014) 080} [\href{https://arxiv.org/abs/1406.7015}{{\ttfamily 1406.7015}}].

\bibitem{Dolan_2014}
B.P.~Dolan, A.~Kostouki, D.~Kubiznak and R.B.~Mann, \emph{{Isolated critical point from Lovelock gravity}}, \href{https://doi.org/10.1088/0264-9381/31/24/242001}{\emph{Class. Quant. Grav.} {\bfseries 31} (2014) 242001} [\href{https://arxiv.org/abs/1407.4783}{{\ttfamily 1407.4783}}].

\bibitem{hu2025quantumanomalytriggersviolation}
Y.-P.~Hu, Y.-S.~An, G.-Y.~Sun, W.-L.~You, D.-N.~Shi, H.~Zhang et~al., \emph{{Quantum anomaly triggers the violation of scaling laws in gravitational system}},  \href{https://arxiv.org/abs/2410.23783}{{\ttfamily 2410.23783}}.

\bibitem{Belhaj_Ahmed_2023}
M.B.~Ahmed, D.~Kubiznak and R.B.~Mann, \emph{{Vortex-antivortex pair creation in black hole thermodynamics}}, \href{https://doi.org/10.1103/PhysRevD.107.046013}{\emph{Phys. Rev. D} {\bfseries 107} (2023) 046013} [\href{https://arxiv.org/abs/2207.02147}{{\ttfamily 2207.02147}}].

\bibitem{Yang_2025}
S.-J.~Yang, S.-P.~Wu, S.-W.~Wei and Y.-X.~Liu, \emph{{Deciphering black hole phase transitions through photon spheres}}, \href{https://doi.org/10.1007/s11433-025-2787-4}{\emph{Sci. China Phys. Mech. Astron.} {\bfseries 68} (2025) 120412} [\href{https://arxiv.org/abs/2505.20860}{{\ttfamily 2505.20860}}].

\bibitem{Ma:2025dee}
M.-S.~Ma, H.-F.~Li and J.-H.~Shi, \emph{{Regular black holes and reductions of thermodynamic phase spaces}}, \href{https://doi.org/10.1007/s11433-025-2753-6}{\emph{Sci. China Phys. Mech. Astron.} {\bfseries 69} (2026) 210411} [\href{https://arxiv.org/abs/2507.09551}{{\ttfamily 2507.09551}}].

\bibitem{Liu:2026dsu}
W.~Liu and Y.-X.~Liu, \emph{{Gravitational perturbations of regular black holes in pure gravity}},  \href{https://arxiv.org/abs/2612.00108}{{\ttfamily 2612.00108}}.

\bibitem{bardeen1968non}
J.~Bardeen, \emph{{Nonsingular general relativistic gravitational collapse, abstract in Proceedings of GR5, Tiflis, USSR (1968)}}, .

\bibitem{Hayward_2006}
S.A.~Hayward, \emph{{Formation and evaporation of regular black holes}}, \href{https://doi.org/10.1103/PhysRevLett.96.031103}{\emph{Phys. Rev. Lett.} {\bfseries 96} (2006) 031103} [\href{https://arxiv.org/abs/gr-qc/0506126}{{\ttfamily gr-qc/0506126}}].

\bibitem{Bueno:2024eig}
P.~Bueno, P.A.~Cano, R.A.~Hennigar and {\'A}.J.~Murcia, \emph{{Dynamical Formation of Regular Black Holes}}, \href{https://doi.org/10.1103/PhysRevLett.134.181401}{\emph{Phys. Rev. Lett.} {\bfseries 134} (2025) 181401} [\href{https://arxiv.org/abs/2412.02742}{{\ttfamily 2412.02742}}].

\bibitem{bueno2024regularblackholespure}
P.~Bueno, P.A.~Cano and R.A.~Hennigar, \emph{{Regular black holes from pure gravity}}, \href{https://doi.org/10.1016/j.physletb.2025.139260}{\emph{Phys. Lett. B} {\bfseries 861} (2025) 139260} [\href{https://arxiv.org/abs/2403.04827}{{\ttfamily 2403.04827}}].

\bibitem{Oliva_2010}
J.~Oliva and S.~Ray, \emph{{A new cubic theory of gravity in five dimensions: Black hole, Birkhoff's theorem and C-function}}, \href{https://doi.org/10.1088/0264-9381/27/22/225002}{\emph{Class. Quant. Grav.} {\bfseries 27} (2010) 225002} [\href{https://arxiv.org/abs/1003.4773}{{\ttfamily 1003.4773}}].

\bibitem{Myers_2010}
R.C.~Myers and B.~Robinson, \emph{{Black Holes in Quasi-topological Gravity}}, \href{https://doi.org/10.1007/JHEP08(2010)067}{\emph{JHEP} {\bfseries 08} (2010) 067} [\href{https://arxiv.org/abs/1003.5357}{{\ttfamily 1003.5357}}].

\bibitem{Dehghani_2012}
M.H.~Dehghani, A.~Bazrafshan, R.B.~Mann, M.R.~Mehdizadeh, M.~Ghanaatian and M.H.~Vahidinia, \emph{{Black Holes in Quartic Quasitopological Gravity}}, \href{https://doi.org/10.1103/PhysRevD.85.104009}{\emph{Phys. Rev. D} {\bfseries 85} (2012) 104009} [\href{https://arxiv.org/abs/1109.4708}{{\ttfamily 1109.4708}}].

\bibitem{LYAPUNOV01031992}
A.M.~Lyapunov, \emph{The general problem of the stability of motion}, \href{https://doi.org/10.1080/00207179208934253}{\emph{International Journal of Control} {\bfseries 55} (1992) 531} [\href{https://arxiv.org/abs/https://doi.org/10.1080/00207179208934253}{{\ttfamily https://doi.org/10.1080/00207179208934253}}].

\bibitem{Hashimoto_2017}
K.~Hashimoto and N.~Tanahashi, \emph{{Universality in Chaos of Particle Motion near Black Hole Horizon}}, \href{https://doi.org/10.1103/PhysRevD.95.024007}{\emph{Phys. Rev. D} {\bfseries 95} (2017) 024007} [\href{https://arxiv.org/abs/1610.06070}{{\ttfamily 1610.06070}}].

\bibitem{Dalui_2019}
S.~Dalui, B.R.~Majhi and P.~Mishra, \emph{{Presence of horizon makes particle motion chaotic}}, \href{https://doi.org/10.1016/j.physletb.2018.11.050}{\emph{Phys. Lett. B} {\bfseries 788} (2019) 486} [\href{https://arxiv.org/abs/1803.06527}{{\ttfamily 1803.06527}}].

\bibitem{Maldacena:2015waa}
J.~Maldacena, S.H.~Shenker and D.~Stanford, \emph{{A bound on chaos}}, \href{https://doi.org/10.1007/JHEP08(2016)106}{\emph{JHEP} {\bfseries 08} (2016) 106} [\href{https://arxiv.org/abs/1503.01409}{{\ttfamily 1503.01409}}].

\bibitem{Cardoso_2009}
V.~Cardoso, A.S.~Miranda, E.~Berti, H.~Witek and V.T.~Zanchin, \emph{{Geodesic stability, Lyapunov exponents and quasinormal modes}}, \href{https://doi.org/10.1103/PhysRevD.79.064016}{\emph{Phys. Rev. D} {\bfseries 79} (2009) 064016} [\href{https://arxiv.org/abs/0812.1806}{{\ttfamily 0812.1806}}].

\bibitem{Fernando_2012}
S.~Fernando, \emph{{Schwarzschild black hole surrounded by quintessence: Null geodesics}}, \href{https://doi.org/10.1007/s10714-012-1368-x}{\emph{Gen. Rel. Grav.} {\bfseries 44} (2012) 1857} [\href{https://arxiv.org/abs/1202.1502}{{\ttfamily 1202.1502}}].

\bibitem{Sota_1996}
Y.~Sota, S.~Suzuki and K.-i.~Maeda, \emph{{Chaos in static axisymmetric space-times. 1: Vacuum case}}, \href{https://doi.org/10.1088/0264-9381/13/5/034}{\emph{Class. Quant. Grav.} {\bfseries 13} (1996) 1241} [\href{https://arxiv.org/abs/gr-qc/9505036}{{\ttfamily gr-qc/9505036}}].

\bibitem{Kan_2022}
N.~Kan and B.~Gwak, \emph{{Bound on the Lyapunov exponent in Kerr-Newman black holes via a charged particle}}, \href{https://doi.org/10.1103/PhysRevD.105.026006}{\emph{Phys. Rev. D} {\bfseries 105} (2022) 026006} [\href{https://arxiv.org/abs/2109.07341}{{\ttfamily 2109.07341}}].

\bibitem{Guo_2022}
X.~Guo, Y.~Lu, B.~Mu and P.~Wang, \emph{{Probing phase structure of black holes with Lyapunov exponents}}, \href{https://doi.org/10.1007/JHEP08(2022)153}{\emph{JHEP} {\bfseries 08} (2022) 153} [\href{https://arxiv.org/abs/2205.02122}{{\ttfamily 2205.02122}}].

\bibitem{Jing:2008an}
J.~Jing and Q.~Pan, \emph{{Quasinormal modes and second order thermodynamic phase transition for Reissner-Nordstrom black hole}}, \href{https://doi.org/10.1016/j.physletb.2007.11.039}{\emph{Phys. Lett. B} {\bfseries 660} (2008) 13} [\href{https://arxiv.org/abs/0802.0043}{{\ttfamily 0802.0043}}].

\bibitem{Berti:2008xu}
E.~Berti and V.~Cardoso, \emph{{Quasinormal modes and thermodynamic phase transitions}}, \href{https://doi.org/10.1103/PhysRevD.77.087501}{\emph{Phys. Rev. D} {\bfseries 77} (2008) 087501} [\href{https://arxiv.org/abs/0802.1889}{{\ttfamily 0802.1889}}].

\bibitem{Liu:2014gvf}
Y.~Liu, D.-C.~Zou and B.~Wang, \emph{{Signature of the Van der Waals like small-large charged AdS black hole phase transition in quasinormal modes}}, \href{https://doi.org/10.1007/JHEP09(2014)179}{\emph{JHEP} {\bfseries 09} (2014) 179} [\href{https://arxiv.org/abs/1405.2644}{{\ttfamily 1405.2644}}].

\bibitem{Mahapatra:2016dae}
S.~Mahapatra, \emph{{Thermodynamics, Phase Transition and Quasinormal modes with Weyl corrections}}, \href{https://doi.org/10.1007/JHEP04(2016)142}{\emph{JHEP} {\bfseries 04} (2016) 142} [\href{https://arxiv.org/abs/1602.03007}{{\ttfamily 1602.03007}}].

\bibitem{Zou:2017juz}
D.-C.~Zou, Y.~Liu and R.-H.~Yue, \emph{{Behavior of quasinormal modes and Van der Waals-like phase transition of charged AdS black holes in massive gravity}}, \href{https://doi.org/10.1140/epjc/s10052-017-4937-z}{\emph{Eur. Phys. J. C} {\bfseries 77} (2017) 365} [\href{https://arxiv.org/abs/1702.08118}{{\ttfamily 1702.08118}}].

\bibitem{Wei:2017mwc}
S.-W.~Wei and Y.-X.~Liu, \emph{{Photon orbits and thermodynamic phase transition of $d$-dimensional charged AdS black holes}}, \href{https://doi.org/10.1103/PhysRevD.97.104027}{\emph{Phys. Rev. D} {\bfseries 97} (2018) 104027} [\href{https://arxiv.org/abs/1711.01522}{{\ttfamily 1711.01522}}].

\bibitem{Wei:2018aqm}
S.-W.~Wei, Y.-X.~Liu and Y.-Q.~Wang, \emph{{Probing the relationship between the null geodesics and thermodynamic phase transition for rotating Kerr-AdS black holes}}, \href{https://doi.org/10.1103/PhysRevD.99.044013}{\emph{Phys. Rev. D} {\bfseries 99} (2019) 044013} [\href{https://arxiv.org/abs/1807.03455}{{\ttfamily 1807.03455}}].

\bibitem{Xu:2019yub}
Y.-M.~Xu, H.-M.~Wang, Y.-X.~Liu and S.-W.~Wei, \emph{{Photon sphere and reentrant phase transition of charged Born-Infeld-AdS black holes}}, \href{https://doi.org/10.1103/PhysRevD.100.104044}{\emph{Phys. Rev. D} {\bfseries 100} (2019) 104044} [\href{https://arxiv.org/abs/1906.03334}{{\ttfamily 1906.03334}}].

\bibitem{Du:2022quq}
Y.-Z.~Du, H.-F.~Li, F.~Liu and L.-C.~Zhang, \emph{{Photon orbits and phase transition for non-linear charged anti-de Sitter black holes}}, \href{https://doi.org/10.1007/JHEP01(2023)137}{\emph{JHEP} {\bfseries 01} (2023) 137} [\href{https://arxiv.org/abs/2204.01007}{{\ttfamily 2204.01007}}].

\bibitem{PhysRevD.111.104009}
P.~Bueno, P.A.~Cano, R.A.~Hennigar and {\'A}.J.~Murcia, \emph{{Regular black holes from thin-shell collapse}}, \href{https://doi.org/10.1103/PhysRevD.111.104009}{\emph{Phys. Rev. D} {\bfseries 111} (2025) 104009} [\href{https://arxiv.org/abs/2412.02740}{{\ttfamily 2412.02740}}].

\bibitem{Aguayo_2025}
M.~Aguayo, L.~Gajardo, N.~Grandi, J.~Moreno, J.~Oliva and M.~Reyes, \emph{{Holographic explorations of regular black holes in pure gravity}}, \href{https://doi.org/10.1007/JHEP09(2025)030}{\emph{JHEP} {\bfseries 09} (2025) 030} [\href{https://arxiv.org/abs/2505.11736}{{\ttfamily 2505.11736}}].

\bibitem{Hennigar_2025}
R.A.~Hennigar, D.~Kubiz{\v{n}}{\'a}k, S.~Murk and I.~Soranidis, \emph{{Thermodynamics of regular black holes in anti-de Sitter space}}, \href{https://doi.org/10.1007/JHEP11(2025)121}{\emph{JHEP} {\bfseries 11} (2025) 121} [\href{https://arxiv.org/abs/2505.11623}{{\ttfamily 2505.11623}}].

\bibitem{Bueno_2020}
P.~Bueno, P.A.~Cano and R.A.~Hennigar, \emph{{(Generalized) quasi-topological gravities at all orders}}, \href{https://doi.org/10.1088/1361-6382/ab5410}{\emph{Class. Quant. Grav.} {\bfseries 37} (2020) 015002} [\href{https://arxiv.org/abs/1909.07983}{{\ttfamily 1909.07983}}].

\bibitem{MarkEFels_2002}
M.E.~Fels and C.G.~Torre, \emph{{The Principle of symmetric criticality in general relativity}}, \href{https://doi.org/10.1088/0264-9381/19/4/303}{\emph{Class. Quant. Grav.} {\bfseries 19} (2002) 641} [\href{https://arxiv.org/abs/gr-qc/0108033}{{\ttfamily gr-qc/0108033}}].

\bibitem{SDeser_2003}
S.~Deser and B.~Tekin, \emph{{Shortcuts to high symmetry solutions in gravitational theories}}, \href{https://doi.org/10.1088/0264-9381/20/22/011}{\emph{Class. Quant. Grav.} {\bfseries 20} (2003) 4877} [\href{https://arxiv.org/abs/gr-qc/0306114}{{\ttfamily gr-qc/0306114}}].

\bibitem{Xie_2025}
H.~Xie and S.-J.~Yang, \emph{{Probing phase transitions of regular black holes in anti-de Sitter space with Lyapunov exponent}}, \href{https://doi.org/10.1140/epjc/s10052-025-15111-y}{\emph{Eur. Phys. J. C} {\bfseries 85} (2025) 1374} [\href{https://arxiv.org/abs/2510.23387}{{\ttfamily 2510.23387}}].

\bibitem{Lei:2024qpu}
Y.-Q.~Lei, X.-H.~Ge and S.~Dalui, \emph{{Thermodynamic stability versus chaos bound violation in D-dimensional RN black holes: Angular momentum effects and phase transitions}}, \href{https://doi.org/10.1016/j.physletb.2024.138929}{\emph{Phys. Lett. B} {\bfseries 856} (2024) 138929} [\href{https://arxiv.org/abs/2404.18193}{{\ttfamily 2404.18193}}].

\bibitem{Bezboruah:2025udi}
G.~Bezboruah, M.B.~Awal and P.~Phukon, \emph{{Lyapunov exponents, phase transitions, and Chaos bound of ModMax AdS black holes}}, \href{https://doi.org/10.1140/epjc/s10052-025-14920-5}{\emph{Eur. Phys. J. C} {\bfseries 85} (2025) 1169} [\href{https://arxiv.org/abs/2508.07832}{{\ttfamily 2508.07832}}].

\end{thebibliography}

\providecommand{\href}[2]{#2}\begingroup\raggedright\endgroup
\end{document}